\documentclass[11pt]{article}
\usepackage[letterpaper,margin=1in]{geometry}
\usepackage[round,authoryear]{natbib}
\usepackage{caption}
\usepackage{graphicx}
\usepackage{amssymb}
\usepackage{amsmath}
\usepackage{amsthm}
\usepackage{float}
\usepackage{url}

\usepackage{multirow}
\usepackage{threeparttable}
\usepackage{booktabs,tabularx}
\usepackage{bm}

\usepackage[section]{placeins}

\usepackage[x11names]{xcolor}
\usepackage[colorlinks]{hyperref}
\AtBeginDocument{\hypersetup{citecolor=DodgerBlue4,linkcolor=DodgerBlue4,urlcolor=DodgerBlue4}}

\graphicspath{{figures/}}
\newcommand{\panel}[1]{\textbf{(#1)}~}      % panel key in captions (house standard)

\usepackage{algorithm}
\usepackage{algpseudocode}
\newtheorem{proposition}{Proposition}

\hypersetup{pdftitle={GeoCRC: Regionally Risk-controlled Spatial Decision Making for Disaster Management},pdfauthor={Xiayin Lou, Ying Jin, Peng Luo}}

\begin{document}

\begin{center}
{\LARGE\bfseries GeoCRC: Regionally Risk-controlled Spatial Decision Making for Disaster Management\par}
\vspace{1.2em}

{\large Xiayin Lou\textsuperscript{1}, Ying Jin\textsuperscript{2} and Peng Luo\textsuperscript{3,*}\par}
\vspace{0.8em}
{\small
\textsuperscript{1}Chair of Cartography and Visual Analytics, Technical University of Munich, Munich, Germany\\
\textsuperscript{2}Department of Statistics and Data Science, The Wharton School, University of Pennsylvania, Philadelphia, PA, USA\\
\textsuperscript{3}School of Earth, Environment, and Sustainability, University of Iowa, Iowa City, IA, USA\\[0.4em]
\textsuperscript{*}Corresponding author: \href{mailto:peng-luo@uiowa.edu}{peng-luo@uiowa.edu}\par}

\vspace{0.6em}
{\small December 2026\par}
\end{center}

\begin{abstract}
\noindent Disaster management relies on high-stakes decisions, such as when to warn, where to send crews and what to inspect first. GeoAI models increasingly inform these decisions, but their predictions remain uncertain, and this uncertainty varies across space. Decisions taken from them can fail, and accuracy alone does not show how often or where. We propose geospatial conformal risk control (GeoCRC), a model-agnostic framework that keeps the risk of such decisions, their expected loss, within a tolerance set by decision makers, in each region. From each region's past events, GeoCRC chooses the least cautious setting that meets the tolerance, reports its cost and defers to experts where they are too few. We illustrate GeoCRC with flood alerts, wildfire flags and post-earthquake intensity estimates in North America. One calibration for the whole territory met its tolerance on average but left whole regions exposed. In the worst regions, 69\% of floods went unwarned, 36\% of large fires unflagged and 32\% of felt-report places underestimated. GeoCRC left no region significantly above its tolerance and, at equal protection of the worst region, needed fewer flood alert days (18 instead of 71 per basin-year). Imperfect GeoAI models can support trustworthy decisions, a step towards decision-centred GeoAI.

\medskip\noindent\textbf{Keywords:} decision-centred GeoAI; conformal risk control; disaster management

\medskip\noindent\textbf{Project page, code and Python package:} \url{https://peng-luo.com/geocrc/}
\end{abstract}

\section{Introduction}\label{sec:intro}

Disaster management aims to protect lives and property from natural hazards. Its decisions are made under time pressure and with incomplete information: when to issue a warning, where to send crews and equipment, whom to evacuate, which buildings to inspect first. Each is weighed against the lives and property it can protect, and a single wrong choice can be costly. These decisions increasingly rest on GeoAI. GeoAI models now detect, map and forecast natural hazards more accurately than ever \citep{reichstein2019deep,janowicz2020geoai,mai2024opportunities}, and some already run in operational warning systems, such as machine-learning flood forecasts used worldwide \citep{nearing2024global}.

Higher accuracy alone, however, does not make a decision safe, because predictions remain uncertain. Some uncertainty cannot be removed: an evening forecast cannot know the rain that has not yet fallen. Some arises when a model is used outside the region or period in which it was fitted \citep{meyer2021predicting,ploton2020spatial}. It also varies across space, as the processes behind the data do \citep{anselin1990spatial,fotheringham2002geographically,goodchild2021replication}, a heterogeneity even proposed as a second law of geography \citep{goodchild2004validity}. Uncertainty is a founding theme of GIScience, which treats geographic data as representations that leave their users unsure about the world \citep{heuvelink1998error,zhang2002uncertainty,couclelis2003certainty,goodchild2020how}. An accuracy score, however, describes a model on average. It neither bounds how often a decision taken from the model will fail nor shows where failures will fall.

A decision taken from an uncertain prediction is a decision under uncertainty. It can fail, and when it will is not known in advance. What can be stated, and agreed, is how often failure is acceptable. In decision theory, the expected loss of a decision rule is called its risk \citep{berger1985statistical}. A natural way to decide under uncertainty is therefore to control this risk, keeping it within a tolerance that the decision maker accepts at the lowest cost the model allows. Forecast verification has long separated the quality of a forecast from its value for a decision \citep{murphy1993good,richardson2000skill}, and decision-focused learning trains models for the decisions they serve \citep{elmachtoub2022smart}. Both optimise an expected value under an assumed model of the uncertainty. Many hazard thresholds in use today, such as a gauge's 2-year flow, rest on expert judgement and do not state how often the decisions they trigger fail (Online Supplement~O5). Conformal prediction attaches intervals with guaranteed coverage to the output of any model \citep{vovk2005algorithmic,lei2018distribution,angelopoulos2023gentle}, and geographic variants adapt these intervals to location \citep{mao2024valid,lou2025geoconformal}. A 70\% interval for tonight's flow, however, contains the true flow on 70\% of nights, most of them without a flood. It quantifies the uncertainty of a prediction but makes no promise about how many floods an alert based on it would miss.

A trustworthy decision in disaster management therefore needs three things from the decision rule built on a model. First, the risk must be the one that matters for the hazard, such as an event that strikes without warning. It must stay within a tolerance that the decision maker sets or that experts agree on. Second, this risk must be kept at the least cost, because warnings, crews and inspections are limited. Third, the guarantee must hold with the few past events that are available, and where these are too few, the decision must go to experts. Operational communities already recommend using AI only where it can be trusted and leaving the decision to experts elsewhere \citep{anderson2026responsible}. What is missing is a principled way to draw that line and to state the risk on each side of it.

Conformal risk control (CRC) offers a starting point \citep{angelopoulos2024conformal}. A decision rule has a setting, such as the forecast level at which an alert is issued. The decision maker states what counts as a failure and how often it may occur on average, for example three floods in ten. CRC then chooses, from past events, the least costly setting that keeps the expected share of failures within this tolerance. The guarantee holds whatever the model and the data distribution, provided that past and future years or events are exchangeable. With too few past events, CRC declines to choose a setting, and the decision can go to experts.

CRC alone, however, controls the risk on average over all past events, and so over the whole territory. Because skill differs between regions, one setting for a whole territory can meet its target on average and still fail where the model is weakest. We therefore propose geospatial conformal risk control (GeoCRC), which applies CRC within regions that agencies already use, such as river basins, fire coordination areas and seismic hazard zones. Each region receives its own setting, learned only from its own earlier events. A region with too few earlier events is deferred to experts. The cost of each regional promise is reported in the units of the decision, such as alert days, fires flagged or area to inspect.

GeoCRC applies to any hazard decision that can be written as a rule with an adjustable setting and a loss that the decision maker defines. We illustrate it with three case studies. The first issues flood alerts from a deep-learning streamflow forecast in 1,207 North American basins. The second flags large wildfires at discovery across the United States. The third estimates earthquake intensity with a model fitted in California and used nationwide. In each case, one setting for the whole territory meets its target on average while whole regions fail. GeoCRC leaves no region significantly above its tolerance, at a cost that it makes visible. The paper makes three contributions:
\begin{itemize}
  \item a decision-level view of GeoAI uncertainty, which controls the risk of a decision rather than the width of an interval;
  \item a protocol for hazard decisions, with events or region-years as units, strictly time-forward calibration, and one promise per region with its cost and a rule for deferral;
  \item evidence from three hazards: one calibration for the whole territory hides regional failures, calibrating within regions removes them, and the conformal correction adds the stated tolerance and the deferral rule.
\end{itemize}

\begin{figure}[t]
\centering
\includegraphics[width=\linewidth]{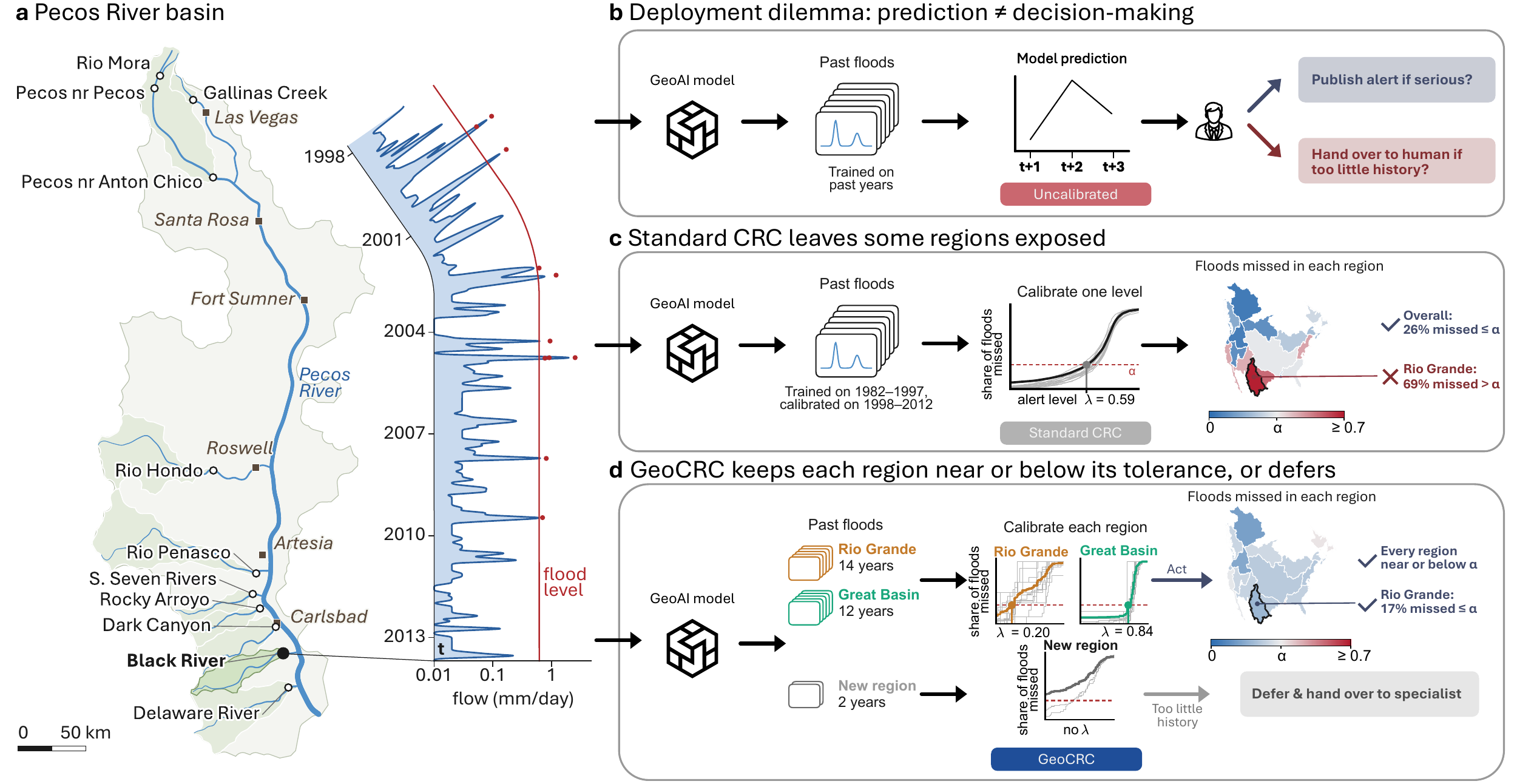}
\caption{From a GeoAI forecast to a regionally risk-controlled flood alert, illustrated with the flood case. \panel{a}The Black River above Malaga, New Mexico (Rio Grande region), its 962~km$^2$ catchment in the Pecos River basin (circles, gauges; squares, towns), and its daily flow from water year 1998 to the decision evening of 11 September 2013 (red line, flood level; red dots, floods). \panel{b}A raw forecast does not say whether to alert, or when to leave the decision to a person. \panel{c}Standard CRC sets one alert level for the whole territory from water years 1998--2012, all regions pooled, which the model has not seen (grey, share of floods missed in each year; black, calibration risk of Eq.~\eqref{eq:calrisk}); $\lambda=0.59$ at $\alpha=0.3$. In 2007--2018 it misses 26\% of floods overall but 69\% in the Rio Grande region. \panel{d}GeoCRC sets one level per region from its own years with floods in that period (bold, calibration risk; $\lambda=0.20$ in the Rio Grande, $0.84$ in the Great Basin). Every region is then near or below $\alpha$, the Rio Grande at 17\%. A region with too few earlier years is deferred: with the two years of the new region, the calibration risk exceeds $\alpha$ at every $\lambda$. Maps, share of floods missed in 2007--2018 (grey at $\alpha$, red above, blue below).}
\label{fig:concept}
\end{figure}

The question we address is therefore not how to make GeoAI more accurate, but how to make trustworthy decisions with the imperfect models that exist. We call this view decision-centred GeoAI: a GeoAI system is judged by the decisions it can support with a stated risk, not only by the accuracy of its predictions. Figure~\ref{fig:concept} summarises the approach with one flood example.

% source: figures/fig_concept.pdf <- hand-assembled in Affinity (figures/modified/concept.afdesign) from experiments/EXP-005-risk-budget/fig_component_*.py (CARD: EXP-005)

\section{Geospatial conformal risk control}\label{sec:method}

\subsection{Risk control keeps the expected loss of a decision within a tolerance}

\begin{figure}[t]
\centering
\includegraphics[width=\linewidth]{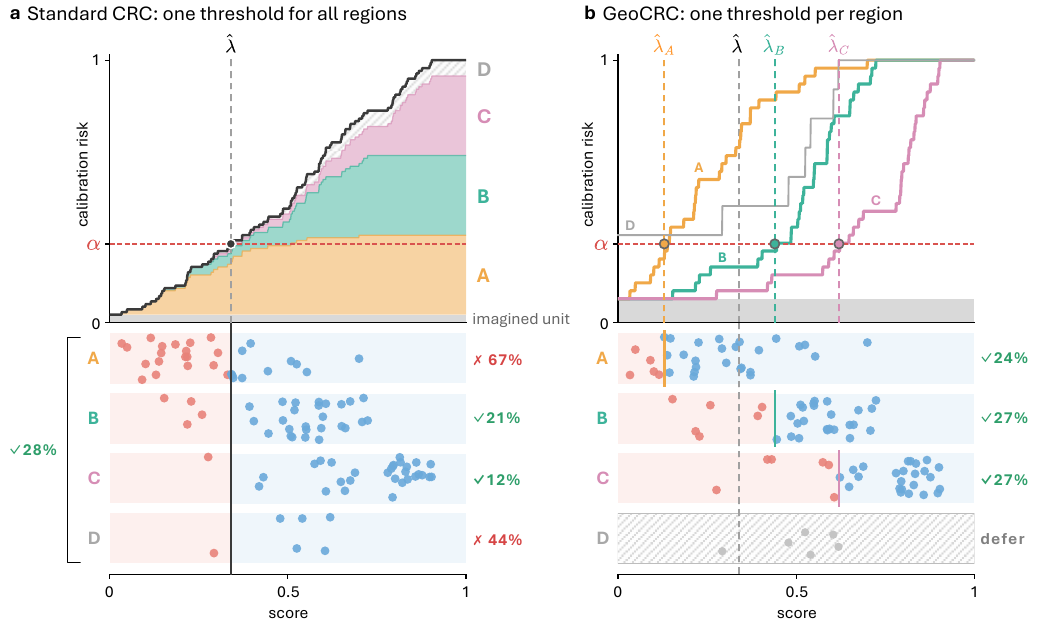}
\caption{An illustration of the standard CRC and GeoCRC procedures in four regions. A rule acts when an event's score reaches $\lambda$; other events are missed (red). Each past unit, a region-period, holds three events, and its loss $L_i(\lambda)$ is the share missed. The calibration risk of Eq.~\eqref{eq:calrisk} (top) includes one imagined unit of loss $B=1$ (grey band). \panel{a}Standard CRC pools the 32 units and takes the highest $\lambda$ at which the calibration risk stays within $\alpha=0.3$: $\hat\lambda=0.34$, where it is 28\% (bracket). The regional parts are calibration risks at this $\hat\lambda$, not observed miss rates; most of D's 44\% comes from its imagined unit. \panel{b}GeoCRC applies the same rule to each region's own units (grey dashed, $\hat\lambda$ of a). Regions A to C receive thresholds of 0.13, 0.44 and 0.62; a lower threshold acts more often. Region D, with two units, starts at $1/3>\alpha$ and is deferred.}
\label{fig:method}
\end{figure}

Risk control starts from a decision rather than from a prediction (Figure~\ref{fig:method}). A decision problem has five ingredients, which Figure~\ref{fig:design} shows for the three case studies. The first is a model fitted beforehand. The second is a decision rule with one adjustable setting, such as the forecast level at which a basin is alerted. The third is a loss that records how far the rule fell short on one unit, such as the share of a region's floods left unwarned in a year. The fourth is a tolerance $\alpha$ for the average loss, set by the decision maker or agreed by experts. The fifth is a cost, such as days on alert.

% source: figures/fig_method.pdf <- Affinity edit of the draft from experiments/EXP-005-risk-budget/fig_method.py (CARD: EXP-005)

We write the setting as $\lambda$ and the loss of unit $u$ as $L_u(\lambda)$. The loss lies between 0 and a maximum $B$, which is 1 when the loss is a share. In the flood and wildfire cases $\lambda$ is a threshold, and a lower $\lambda$ is a more cautious rule, so the loss cannot decrease with $\lambda$. In the earthquake case $\lambda$ is a safety margin, a larger $\lambda$ is more cautious, and the supremum in Eq.~\eqref{eq:crc} becomes an infimum. The risk of a setting is its expected loss, $R(\lambda)=\mathbb{E}[L_u(\lambda)]$, and its cost moves the other way: a more cautious setting costs more. Risk control chooses $\lambda$ so that $R(\lambda)\le\alpha$. Among the settings that qualify, the least cautious one is therefore the cheapest. This differs from maximising accuracy, which judges the model rather than the rule, and from minimising risk, which does not weigh what caution costs.

\subsection{Conformal risk control sets the rule from past units}

Conformal risk control \citep{angelopoulos2024conformal} chooses $\lambda$ from $n$ past units. It averages their loss curves together with one imagined unit of maximum loss $B$, which gives the calibration risk
\begin{equation}
  \hat R^{+}_n(\lambda)=\frac{1}{n+1}\Big(\sum_{i=1}^{n}L_i(\lambda)+B\Big).\label{eq:calrisk}
\end{equation}
It then takes the least cautious setting at which the calibration risk stays within $\alpha$ (Figure~\ref{fig:method}a):
\begin{equation}
  \hat\lambda=\sup\big\{\lambda:\ \hat R^{+}_n(\lambda)\le\alpha\big\}.\label{eq:crc}
\end{equation}
The guarantee requires past and new units to be exchangeable; roughly, the new unit must behave like one more draw from the same process as the past ones. Under this condition, and for any model and any distribution of the data,
\begin{equation}
  \mathbb{E}\big[L_{n+1}(\hat\lambda)\big]\le\alpha .\label{eq:guarantee}
\end{equation}
In words, the risk of the chosen setting, averaged over future units, does not exceed the tolerance.

The calibration risk is a deliberately cautious stand-in for the risk. Asking it to stay within $\alpha$ is the same as asking the average past loss to stay within an effective target,
\begin{equation}
  \frac{1}{n}\sum_{i=1}^{n}L_i(\lambda)\le\alpha_n=\alpha-\frac{B-\alpha}{n}.\label{eq:effective}
\end{equation}
Three consequences follow, and each matters in disaster management. First, $\alpha_n$ is negative when $n<B/\alpha-1$. No setting then qualifies unless there are at least $n_{\min}=\lceil B/\alpha-1\rceil$ past units, for example nine at $\alpha=0.1$. With fewer, CRC declines to choose, and the decision is left to people (region D in Figure~\ref{fig:method}b). Second, a short history makes the rule cautious, because the past losses must stay well below $\alpha$. Third, a rule that compares the average past loss with $\alpha$ itself, the plug-in, equals CRC at the larger tolerance $\alpha+(B-\alpha)/(n+1)$ (Supplementary Section~S1). With ten past units at $\alpha=0.1$, that tolerance is 0.18.

Conformal prediction, widely used to attach uncertainty to GeoAI predictions \citep{vovk2005algorithmic,lei2018distribution,mao2024valid,lou2025geoconformal}, is a special case of CRC. In it, the decision is a prediction set $C_\lambda$ that shrinks as $\lambda$ grows, and the loss is the zero-one miss $L_i(\lambda)=\mathbf{1}\{Y_i\notin C_\lambda(X_i)\}$. Eq.~\eqref{eq:crc} then returns the usual conformal quantile, and Eq.~\eqref{eq:guarantee} becomes the coverage guarantee $P\{Y_{n+1}\in C_{\hat\lambda}(X_{n+1})\}\ge 1-\alpha$. CRC lets the decision maker replace this loss by the one that the decision actually incurs. Related work controls such risks with high probability \citep{bates2021distribution} and controls several risks at once \citep{angelopoulos2025learn}. Other extensions relax exchangeability \citep{farinhas2024nonexchangeable} and handle losses that are not monotone \citep{angelopoulos2026nonmonotonic}.

The loss is where knowledge of the hazard enters. The decision maker chooses what is limited as the loss and what is spent as the cost, and both are inputs. An agency can replace our flood level and tolerance by its own flood stages and tolerance without changing the method. The cost is not controlled but reported. Repeating the calibration for a range of tolerances shows what each level of risk costs, the trade-off drawn in panel d of each case figure.

\subsection{Hazard decisions pose four challenges for CRC}

The guarantee of Eq.~\eqref{eq:guarantee} rests on past units that can stand in for the new one. Hazard decisions strain this assumption in four ways.

\emph{The unit is the event, not the place.} Places hit by the same flood season, fire season or earthquake share the same weather and the same model error. They are therefore not exchangeable with each other. Calibrating on some places of an event and testing on others uses information that does not exist when the decision is due, and it can overstate performance \citep{roberts2017cross,ploton2020spatial}. The unit of a guarantee must therefore be the event, the season or the region-year. The loss of a unit is the share of its floods, fires or places that the decision gets wrong.

\emph{Only the past is known.} When a decision is due, only earlier events are labelled. The setting for a year may use only units completed before it, and the model must not have seen them.

\emph{One calibration hides regional failures.} If losses differ systematically between regions, the units of a whole territory are not exchangeable. Eq.~\eqref{eq:guarantee} then holds only as an average over the territory. It can be met while a whole region, often the one in which the model is weakest, sits far above $\alpha$ (region A in Figure~\ref{fig:method}a).

\emph{History is short.} Hazard events are rare, and a region may have only a handful of earlier events. Because no setting qualifies with fewer than $n_{\min}$ past units, a rule calibrated more locally reaches this limit sooner. It must then say what happens when it does (region D in Figure~\ref{fig:method}b).

\subsection{GeoCRC calibrates the decision within regions}

GeoCRC answers these challenges by applying CRC separately in each region. Its unit is the event or the region-year, it calibrates only on strictly earlier units, and it defers where history is short. Let the territory be divided into regions $g$, fixed before calibration and defined without the labels. Let $g(u)$ and $t(u)$ be the region and the time of unit $u$. For a new unit in region $g$ at time $t$, GeoCRC uses only the earlier units of the same region,
\begin{equation}
  \mathcal{C}_g(t)=\{u:\ g(u)=g,\ t(u)<t\},\qquad n_g(t)=|\mathcal{C}_g(t)|.
\end{equation}
With losses in $[0,1]$, so that $B=1$, it proceeds as in Algorithm~\ref{alg:geocrc} (Figure~\ref{fig:method}b). The steps are repeated before each new year or event, so the setting of a region adapts as its history grows. Each decision ends in one of three outcomes: certified with its cost, certified but non-informative, or deferred. A non-informative region is one in which only the most cautious action, such as an alert on every day, meets the tolerance. The open-source Python package \texttt{geocrc} implements Algorithm~\ref{alg:geocrc} for any model and loss (\texttt{pip install geocrc}; see Data and code availability).

\begin{algorithm}[t]
\caption{GeoCRC}\label{alg:geocrc}
\begin{algorithmic}[1]
\Require frozen model; rule with settings $\lambda$ ordered by caution; losses in $[0,B]$; tolerance $\alpha$; regions fixed before calibration
\For{each decision time $t$}
  \For{each region $g$}
    \State $\mathcal{C}_g(t)\gets$ labelled units of region $g$ that contain an event and ended before $t$; $n\gets|\mathcal{C}_g(t)|$
    \If{$n<n_{\min}=\lceil B/\alpha-1\rceil$}
      \State \textbf{defer} the decision to experts
    \Else
      \State $\hat\lambda_g\gets$ least cautious $\lambda$ with $\hat R^{+}_n(\lambda)\le\alpha$ on $\mathcal{C}_g(t)$ \Comment{Eqs.~\eqref{eq:calrisk} and \eqref{eq:crc}}
      \State if $\hat\lambda_g$ is the most cautious setting, mark the region \textbf{non-informative}
      \State report $\hat\lambda_g$ and its cost in the units of the decision
    \EndIf
  \EndFor
  \State add the units of time $t$ to the history once their labels are known
\EndFor
\end{algorithmic}
\end{algorithm}

Standard CRC, the reference rule of Section~\ref{sec:comparison}, applies Eq.~\eqref{eq:crc} once to the whole territory. Its unit is a year or an event pooled over all regions, the unit over which a single promise is exchangeable. The pooled loss of year $t$ is an average of the regional losses, weighted by their numbers of events $N_{g,t}$:
\begin{equation}
  L_t(\lambda)=\sum_g w_{g,t}\,L_{g,t}(\lambda),\qquad w_{g,t}=N_{g,t}\Big/\sum_h N_{h,t}.
\end{equation}
The promise of standard CRC constrains only this average, and a region with few events barely moves it. In the earthquake case, the single margin keeps the mean loss over the 102 scored events at 0.086, within $\alpha=0.1$. It does so because 79 western events at 0.019 outweigh 23 central-eastern events at 0.315.

The regions should be ones that agencies or disciplines already use, such as hydrological basins, fire coordination areas and seismic hazard domains. Such regions keep the promise interpretable and avoid learning the regions from the same labels they are meant to protect. Choosing them is a regionalisation problem \citep{duque2007supervised} with a trade-off. Smaller regions follow the model's errors more closely, but each unit holds fewer events. Unit losses are then noisier, and more years lack an event. Where the unit is an event, the history itself is shorter. Through $\alpha_n$, a shorter history makes the rule more cautious and, at strict tolerances, makes it defer (Online Supplement~O7).

\subsection{GeoCRC controls the regional risk on average}\label{sec:guarantee}

\begin{proposition}\label{prop:regional}
Fix a region $g$ and a time $t$ with $n_g(t)\ge n_{\min}$, and let $\hat\lambda_g$ be the setting chosen by Algorithm~\ref{alg:geocrc}. If the loss functions of the units in $\mathcal{C}_g(t)$ and of the new unit of region $g$ are exchangeable, and the new unit contains an event, then its expected loss under $\hat\lambda_g$ is at most $\alpha$.
\end{proposition}

The proof is the argument of \citet{angelopoulos2024conformal} applied to the units of one region. The regions and the calibration sets are fixed by location and time. The only selection by label, whether a unit contains an event, is applied alike to past and new units (Supplementary Section~S1). Conditioning on them therefore does not break exchangeability. Statistically, GeoCRC is therefore group-conditional, or Mondrian, risk control with regions as groups \citep{vovk2005algorithmic}. Conformal prediction has guarantees for groups fixed in advance \citep{romano2020malice}, for many overlapping groups \citep{jung2023batch} and for a chosen class of covariate shifts \citep{gibbs2025conformal}. When groups are many and small, it can borrow strength across them \citep{ding2023class}. Spatial variants adapt intervals to location by weighting nearby calibration data \citep{mao2024valid,lou2025geoconformal}. GeoCRC complements decision-focused learning \citep{elmachtoub2022smart}. It needs no retraining, because it is a post-hoc layer on any model, and it gives a guarantee rather than an optimised expectation.

The promise is an average over the future units of a region. It is not a promise for each place, event or year, and a single flood season may exceed $\alpha$. It also averages over the past units, so the setting of a single year can be unlucky. It rests on exchangeability over time within a region. Gradual change in a model's skill, or in how events are recorded, can weaken it. Strictly time-forward calibration limits this exposure but does not remove it \citep{farinhas2024nonexchangeable}. A deferred region shows where history is too short for a promise, and a non-informative one where the model does no better than constant caution.

\section{Case studies}\label{sec:cases}

\begin{figure}[t]
\centering
\includegraphics[width=\linewidth]{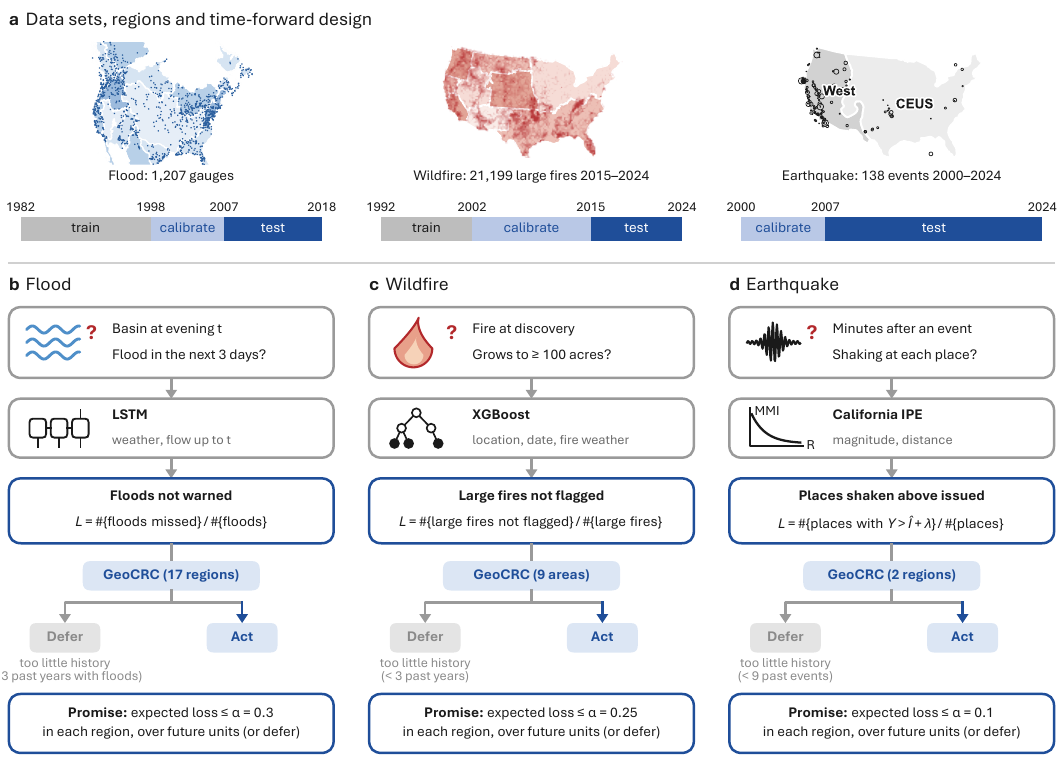}
\caption{Design of the three case studies. \panel{a}Data, regions and time-forward design: 1,207 flood gauges in 17 HydroBASINS regions, 21,199 large fires of 2015--2024 in nine Geographic Area Coordination Centers (GACCs), and 138 earthquakes of 2000--2024 in two ground-motion regions. The unit is a region-year for floods, an area-year for wildfires and an event for earthquakes. \panel{b--d}For each hazard: the decision, the model, the loss that is controlled and the two outcomes of GeoCRC. A region with fewer than $n_{\min}$ earlier units is deferred; otherwise the expected loss of the region is at most $\alpha$. Costs are days on alert per basin-year, the share of small fires flagged and the area issued Modified Mercalli intensity (MMI) VI or more per event. Supplementary Table~S1 lists all settings.}
\label{fig:design}
\end{figure}

We applied GeoCRC to three hazard decisions in North America (Figure~\ref{fig:design}; Supplementary Table~S1). Each decision is taken by a different agency, affects people in a different way and fails in a different way. What counts as a failure is therefore set by the decision and its users, not by the model. The models also differ: a deep-learning forecast, a machine-learning classifier and a physical model used outside the region in which it was fitted. This section shows how GeoCRC decides in each case, and Section~\ref{sec:comparison} compares it with two reference rules.

% source: figures/fig_design.pdf <- experiments/EXP-005-risk-budget/fig_design.py (CARD: EXP-005)

The three cases share one protocol (Figure~\ref{fig:design}a). Each model is fitted and frozen before calibration starts. Each scored unit, a region-year or an event, is then decided with all earlier units of its region. No unit is therefore calibrated with itself or with later units. A unit enters calibration and the loss averages only if it contains an event. This means a region-year with floods, a GACC-year with large fires, or an earthquake with at least 30 felt-report boxes (Supplementary Section~S1). The tolerances are set per case below, and the conclusions hold for tolerances from 0.1 to 0.5 (panel d of each case figure; Online Supplement~O4).

For each region we report the mean loss over its scored units. We test whether it exceeds $\alpha$ with a one-sided $t$ test, adjusted across regions with the Holm procedure \citep{holm1979simple}. A region \emph{fails} if its test rejects. A rule calibrated exactly at $\alpha$ places about half of the regions above $\alpha$ by chance, so a point estimate above $\alpha$ is not a failure. We also test whether regional losses are more dispersed than chance, by comparing the spread of regional mean losses with region labels permuted within each year. With only two regions, the earthquake case does not use this test. Costs are given in the units of each decision and pooled over all basins, fires or events of a region. With 10 to 12 scored units per region in the flood and wildfire cases, these tests detect only clear regional failures (Online Supplement~O3).

\subsection{Flood alerts from a deep-learning forecast}

Each evening a flood agency decides whether to alert a basin for the next three days. For the people living there, the worst failure is a flood that arrives without warning, leaving no time to leave or to protect property. A flood is an event that begins when observed flow first exceeds the basin's 2-year flow, roughly the warning level of operational systems \citep{nearing2024global}. GeoCRC sets the alert level: a basin is alerted when the forecast of its highest flow over the next three days reaches $\lambda$ times the model's own 2-year flow. The loss of a region-year is the share of its floods not warned one to three days ahead. Each day on alert ties up staff, and frequent false alarms can erode trust, so the cost is days on alert. The tolerance $\alpha=0.3$ allows three floods in ten to go unwarned on average. A stricter tolerance would require near-constant alerts in flash-flood regions (Section~\ref{sec:cost}).

The forecast comes from a long short-term memory (LSTM) network \citep{kratzert2019towards}, trained on 1,207 Caravan basins in the United States and Canada \citep{kratzert2023caravan} for water years 1982--1997 and then frozen. It uses only the weather and the gauge record up to the evening of the decision. The regions are 17 HydroBASINS level-3 regions \citep{lehner2013global}. Calibration starts in water year 1998, and the 204 region-years of 2007--2018 are scored (Supplementary Section~S2).

% source: figures/fig_flood-method.pdf <- experiments/EXP-003-flood-lstm/figure_redesign_2026-10-13/final/fig_flood_method.py (CARD: EXP-003)
\begin{figure}[p]
\centering
\includegraphics[width=\linewidth]{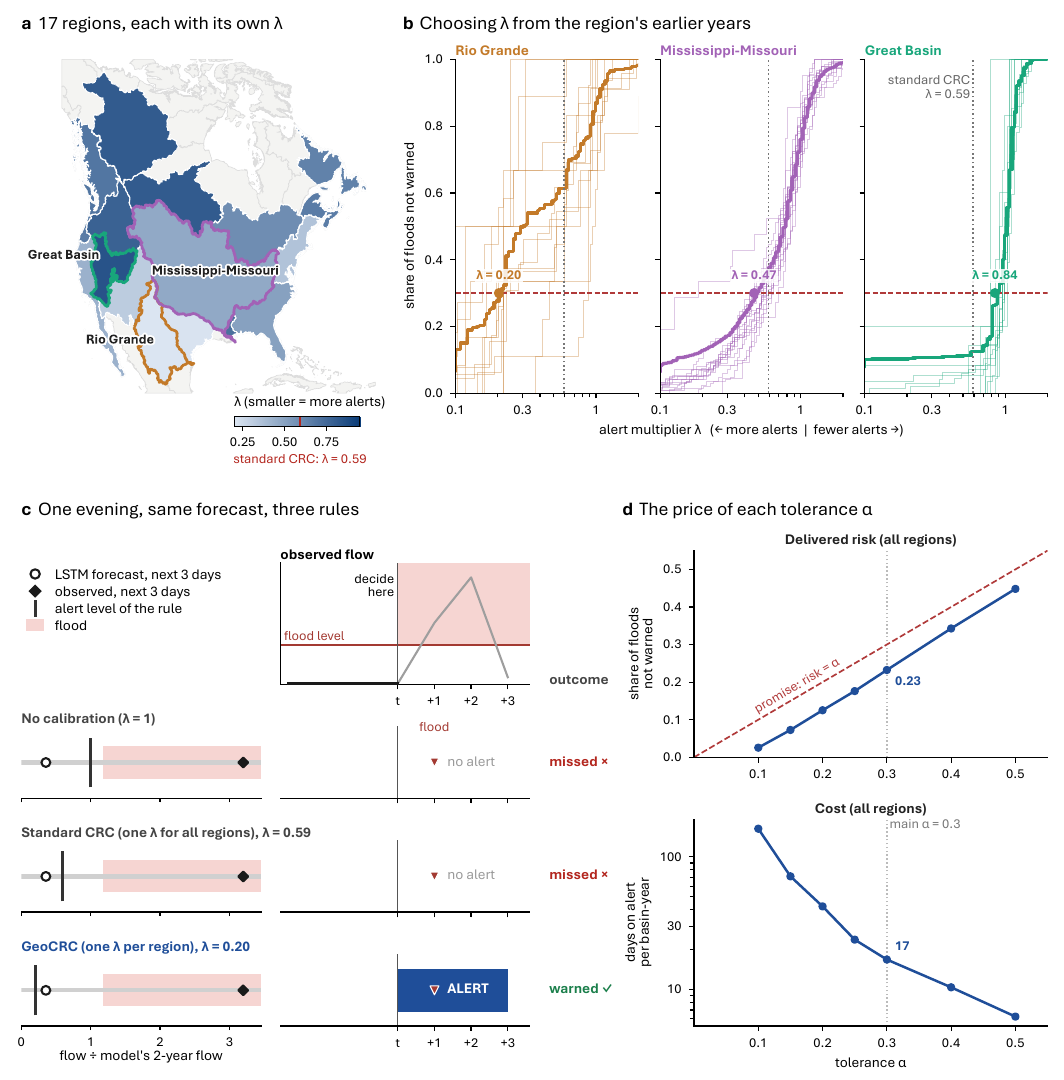}
\caption{How GeoCRC sets flood alerts. \panel{a}GeoCRC's multiplier $\lambda$ in each region in water year 2013; red tick, standard CRC ($\lambda=0.59$). \panel{b}Choosing $\lambda$ in the three outlined regions: thin lines, the share of floods not warned in each earlier year; bold, their average plus one imagined year with every flood missed. The region takes the largest $\lambda$ at which the bold line reaches $\alpha=0.3$; dotted, standard CRC. \panel{c}One evening and three rules at the Black River above Malaga, New Mexico, on 11 September 2013. A rule alerts when the forecast of the next three days (open circle) reaches its alert level (tick). Flows in the rule rows are divided by the model's own 2-year flow; pink, flows above the flood level. \panel{d}Share of floods not warned (top) and days on alert per basin-year (bottom) under GeoCRC, all regions pooled; red diagonal, risk equal to $\alpha$; dotted, $\alpha=0.3$.}
\label{fig:flood-method}
\end{figure}

\paragraph{GeoCRC sets a different alert level in each region} The multiplier $\lambda$ ranges from about 0.2 in the Texas Gulf and the Rio Grande to about 0.8 in the snowmelt-dominated northern regions and the Great Basin (Figure~\ref{fig:flood-method}a,b). A low multiplier means that the forecast must be trusted at a small fraction of its own flood level. This is the case where floods are short and intense and the forecast rises late. On the evening of Figure~\ref{fig:flood-method}c, the forecast at the Black River reached only the Rio Grande level of GeoCRC, and the flood that followed was warned.

\paragraph{Each region keeps its promise at its own price} No region is significantly above 0.3. Two regions sit slightly above it by point estimate (0.32 and 0.33). Chance alone would place five to eleven of the 17 there if every region sat exactly at 0.3 (Online Supplement~O3). The promise costs 16.8 days on alert per basin-year over the continent, but this cost differs widely between regions. The Rio Grande region needs 58 days and the US Northeast 31, whereas the Columbia needs 12 and the Great Basin 8.

\subsection{Flags for large wildfires at discovery}

When a wildfire is reported, a dispatcher decides whether it receives escalated initial attack, with more resources than usual. Most fires stay small. The worst failure is a fire that will grow large but receives only the usual response, because it may then escape initial attack. GeoCRC sets the cut-off $\lambda$: a fire is flagged for escalation when its predicted probability of growing large reaches $\lambda$. The loss of an area-year is the share of its large fires, those reaching 100 acres, that are not flagged at discovery. Flags on fires that stay small send crews where they are not needed, so the cost is the share of small fires flagged. The tolerance $\alpha=0.25$ allows one large fire in four to go unflagged on average. It is looser than for earthquakes because an unflagged fire still receives the usual initial attack.

An XGBoost classifier \citep{chen2016xgboost}, trained on the fires of 1992--2001 in the Fire Program Analysis fire-occurrence database \citep{short2026fpafod} and then frozen, predicts the probability that a fire grows large. It uses the fire's location, the day of year and the fire weather of the day before discovery \citep{abatzoglou2013development}, with an out-of-sample AUC of 0.77. The regions are the nine Geographic Area Coordination Centers (GACCs) that coordinate fire resources \citep{nifc2024gacc}. Calibration starts in 2002, and the 90 area-years of 2015--2024 are scored.

% source: figures/fig_wildfire-method.pdf <- experiments/EXP-004-fpa-fod/figure_redesign/fig_fire_method.py (CARD: EXP-004)
\begin{figure}[p]
\centering
\includegraphics[width=\linewidth]{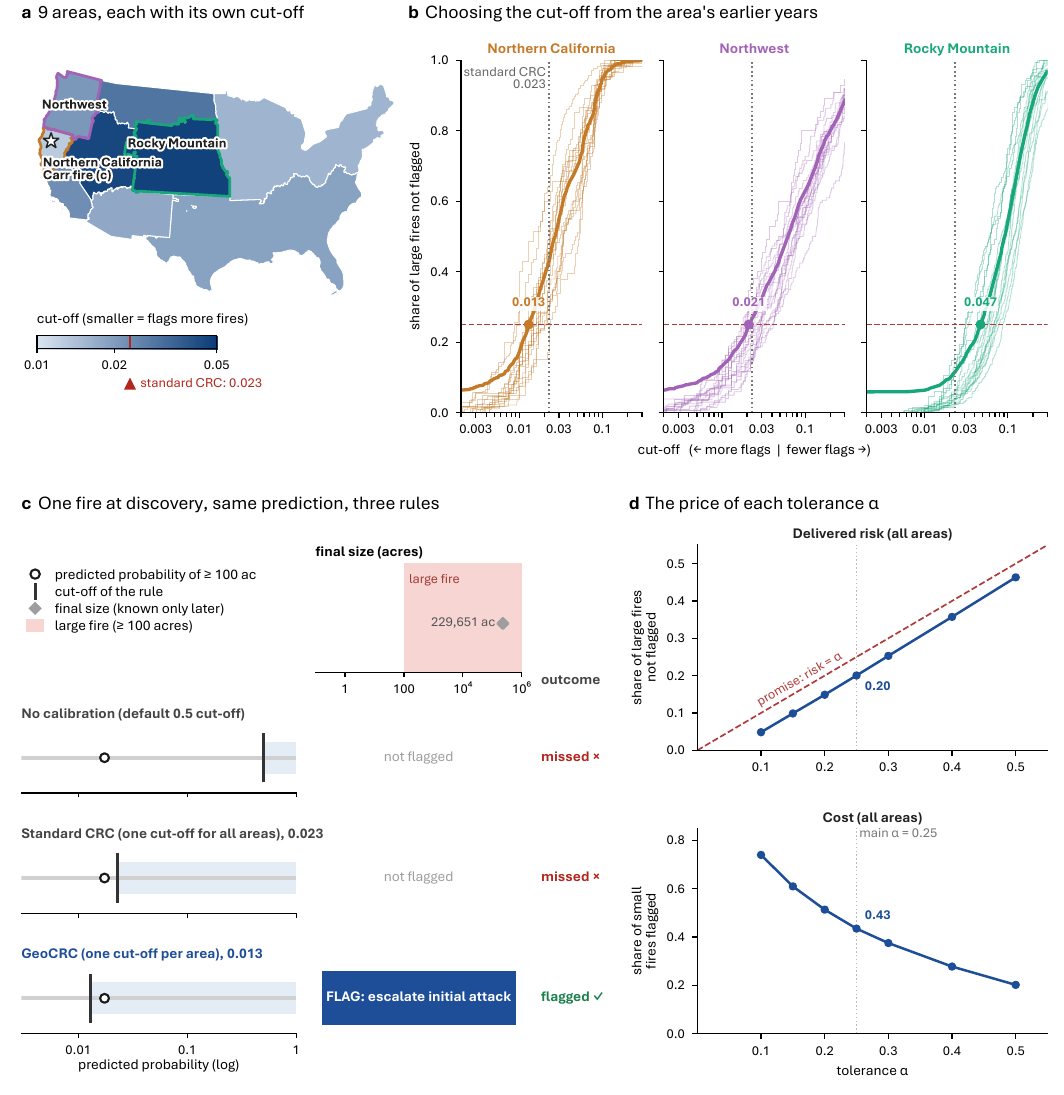}
\caption{How GeoCRC sets the flag for new wildfires. \panel{a}GeoCRC's cut-off in each GACC in 2018; red tick, standard CRC (0.023); star, the fire in (c). \panel{b}Choosing the cut-off in the three outlined areas from 2002--2017, as in Figure~\ref{fig:flood-method}b, at $\alpha=0.25$. \panel{c}One fire and three rules: the Carr fire, Northern California, 23 July 2018. \panel{d}Share of large fires not flagged (top) and share of small fires flagged (bottom) under GeoCRC, all areas pooled; dotted, $\alpha=0.25$.}
\label{fig:wildfire-method}
\end{figure}

\paragraph{GeoCRC sets a different cut-off in each area} Each GACC receives its own cut-off, chosen from its earlier fire years (Figure~\ref{fig:wildfire-method}a,b). The Carr fire in Northern California shows the effect (Figure~\ref{fig:wildfire-method}c). Its predicted probability at discovery lay below the cut-off of standard CRC but above that of its area, so only GeoCRC flagged it. The fire grew to 229,651 acres.

\paragraph{Each area keeps its promise at its own cost} With one cut-off per GACC no area is above the tolerance, and the highest mean is 0.23. The rule flags about 36,000 fires a year and catches 1,708 of 2,120 large fires a year. The cost differs between areas. GeoCRC flags 64\% of small fires in the Rocky Mountains, 55\% in the Great Basin and 59\% in Northern California, but only 22\% in the Eastern Area.

\subsection{Earthquake intensity from a transferred model}

Minutes after an earthquake, an agency estimates the shaking intensity at each place and can send inspectors first where it expects damage \citep{wald1999trinet}. A place whose shaking is underestimated may be inspected late, although its buildings may be damaged. GeoCRC sets a margin $\lambda$ that is added to the predicted intensity at every place. The loss of an event is the share of its felt-report places whose reported intensity lies above the issued one. We count all felt-report places, not only damaging ones, because the map also informs the public and most events have no damaging shaking. Issuing high intensity over too wide an area spreads inspection teams thin. The cost is therefore the area issued intensity VI or more on the Modified Mercalli scale (MMI), roughly where slight damage begins. The tolerance is the strictest of the three, $\alpha=0.1$, reflecting the direct threat to people in damaged buildings.

The model is the intensity prediction equation (IPE) of \citet{atkinson2007did}, which predicts intensity from magnitude and distance. We used its California coefficients across the conterminous United States, a deliberate case of a model used outside the region in which it was fitted. Observed intensity comes from ``Did You Feel It?'' reports for 138 mainshocks of magnitude 4.5 or more in 2000--2024 \citep{wald1999utilization,gardner1974sequence}. The regions are the western (West) and central-eastern (CEUS) ground-motion regions of the US National Seismic Hazard Model \citep{frankel1996national,petersen2020update}. The 102 events of 2007--2024, after the IPE was published, are scored, with calibration from 2000. Earlier events may overlap the IPE's fitting data, but calibrating on later events gives the same western result (Online Supplement~O6).

% source: figures/fig_earthquake-method.pdf <- experiments/EXP-001-earthquake-ipe/figure_redesign/fig_eq_method.py (CARD: EXP-001)
\begin{figure}[p]
\centering
\includegraphics[width=\linewidth]{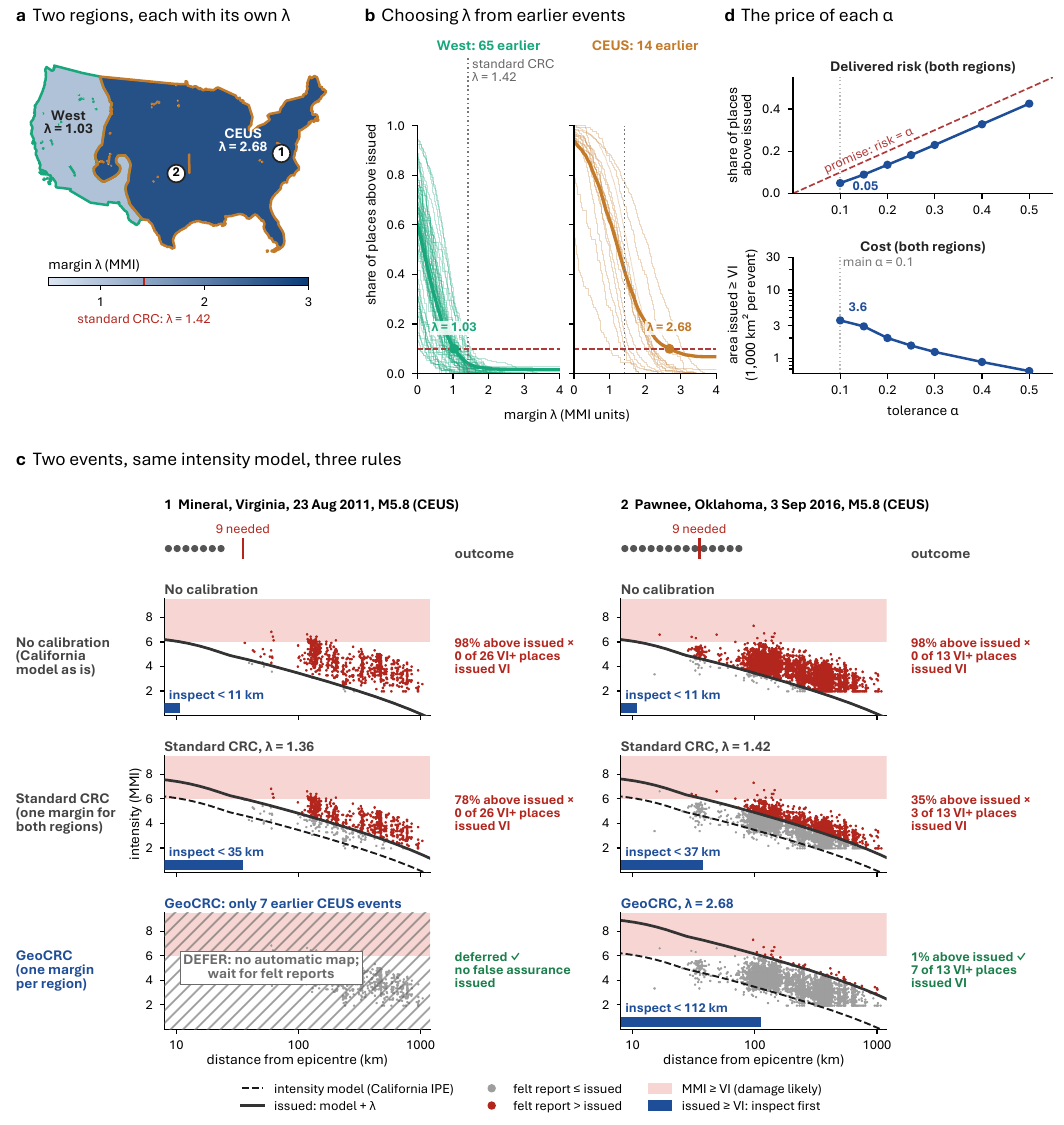}
\caption{How GeoCRC issues post-earthquake intensity, and when it defers. The issued intensity is the model's intensity plus a margin $\lambda$. \panel{a}GeoCRC's margin in each region at the time of the 2016 Pawnee earthquake; red tick, standard CRC (1.42); numbered circles, the events in (c). \panel{b}Choosing the margin from a region's earlier events, as in Figure~\ref{fig:flood-method}b, at $\alpha=0.1$. \panel{c}Two CEUS events of magnitude 5.8: Mineral, Virginia, 2011, with seven earlier CEUS events (dots), is deferred; Pawnee, Oklahoma, 2016, with 14, is certified. Felt reports, collected afterwards, against distance (red, above the issued intensity), the model (dashed) and the issued intensity (solid); blue bars, places issued VI or more. \panel{d}Share of places above the issued intensity (top) and area issued VI or more per event (bottom) under GeoCRC; dotted, $\alpha=0.1$.}
\label{fig:earthquake-method}
\end{figure}

\paragraph{GeoCRC issues a larger margin where the model was not fitted} At the time of the 2016 Pawnee earthquake, GeoCRC added 1.03 intensity units in the West and 2.68 in the CEUS to the predicted intensity (Figure~\ref{fig:earthquake-method}a,b). Both regions stay within the tolerance over 2007--2024: 0.057 of felt-report places in the West and 0.015 in the CEUS lie above the issued intensity. The price is paid where the model is weak: intensity VI or more is issued over 9,109~km$^2$ per decided CEUS event, against 2,279~km$^2$ in the West. The larger CEUS margin compensates for an equation that predicts too fast a decay of shaking with distance for the stable continental interior. Part of it is also the price of a short history. With 14 earlier CEUS events at the time of Pawnee, the past losses had to average at most $\alpha_n=0.036$ (Eq.~\eqref{eq:effective}). The plug-in, which does not pay this price, leaves a CEUS loss of 0.082.

\paragraph{GeoCRC defers where history is thin} With $\alpha=0.1$, a region needs nine earlier events, which the CEUS reached only in November 2011. GeoCRC therefore deferred the four earliest CEUS events (2008--2011) to experts, among them the 2011 Mineral, Virginia, earthquake (Figure~\ref{fig:earthquake-method}c). A deferral does not produce a correct map. It avoids a false assurance where a transferred model has too little local history.

\section{GeoCRC protects the regions that standard CRC leaves exposed}\label{sec:comparison}

The simplest use of conformal risk control is one calibration for a whole territory. This section asks what such a single promise means for each region. We compare GeoCRC with two reference rules on the same scored units. \emph{No calibration} uses the model's default setting: an alert at the model's own 2-year flow ($\lambda=1$), the classifier's default cut-off of 0.5, and the IPE without a margin. \emph{Standard CRC} is Eq.~\eqref{eq:crc} without regions: a single calibration over the whole territory, with one unit per year or event.

The comparison shows the same pattern in all three cases. Standard CRC keeps its overall promise, but the regions in which the model is weakest fall short of it, while those in which it is strongest are over-protected. GeoCRC brings each region toward its tolerance. Its costs show a reallocation rather than a free gain: they rise where the model is weak and fall where it is strong. Section~\ref{sec:exposed} shows this in each case, and Section~\ref{sec:cost} shows what the regional promises cost.

\subsection{Calibrating within regions removes the regional failures}\label{sec:exposed}

% source: figures/fig_flood-results.pdf <- experiments/EXP-003-flood-lstm/figure_redesign_2026-10-13/final/fig_flood_results.py (CARD: EXP-003)
\begin{figure}[p]
\centering
\includegraphics[width=\linewidth]{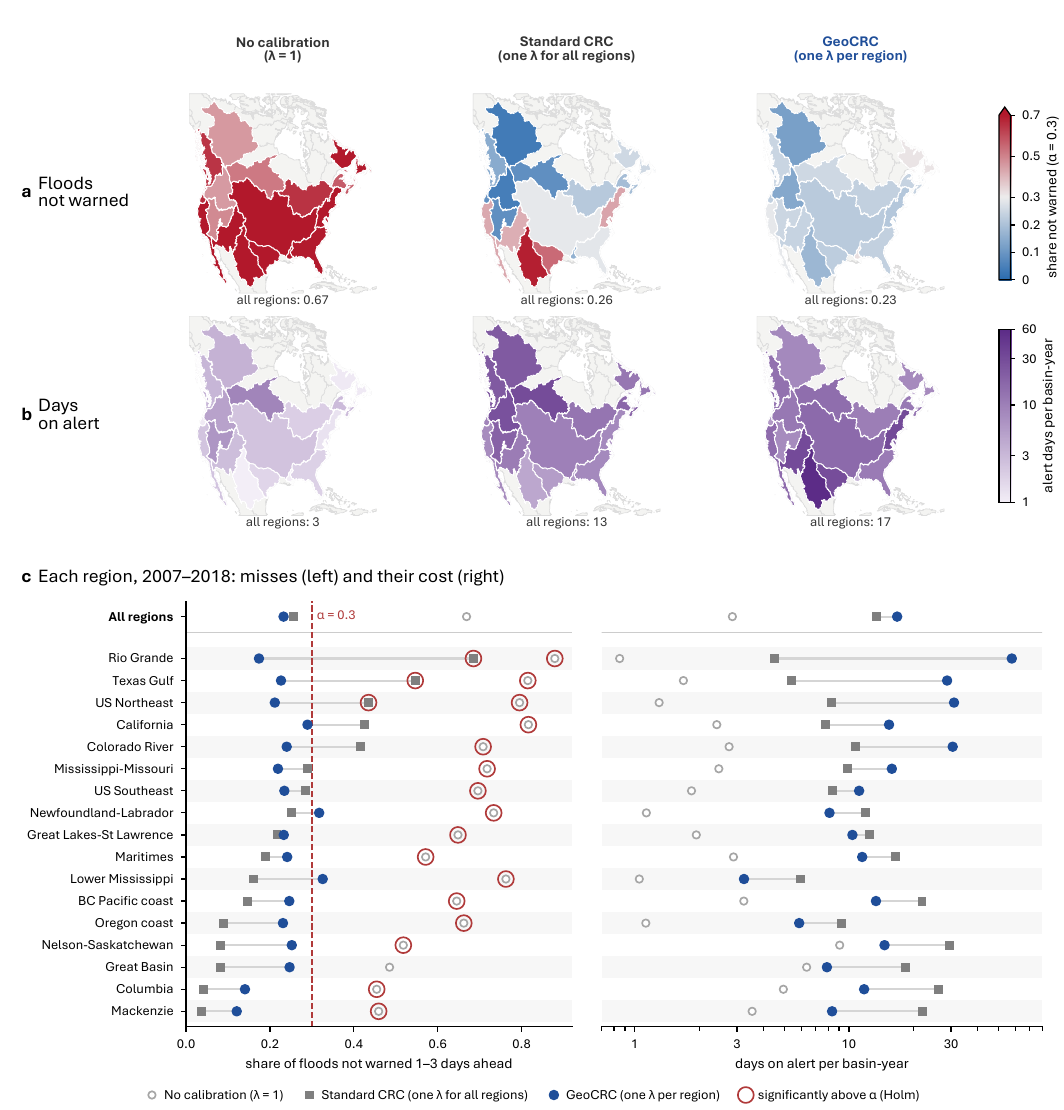}
\caption{Standard CRC misses floods in flash-flood regions; GeoCRC evens out the misses and shows where alerts are spent. \panel{a}Share of floods not warned one to three days ahead in each region, 2007--2018, under the three rules at $\alpha=0.3$ (grey at $\alpha$, red above, blue below). \panel{b}Days on alert per basin-year, mostly false alarms. \panel{c}Both quantities per region, ordered by the misses of standard CRC; top row, all regions; red rings, significantly above $\alpha$ (one-sided $t$ test with Holm adjustment, per rule).}
\label{fig:flood-results}
\end{figure}

\paragraph{Standard CRC leaves flash-flood regions exposed} Alerting at the model's own 2-year flow, without calibration, leaves 67\% of floods unwarned. Standard CRC meets its continental promise, with 26\% of floods unwarned overall. It leaves, however, 69\% unwarned in the Rio Grande region, 55\% in the Texas Gulf and 43\% in the US Northeast, each significantly above 0.3 (Figure~\ref{fig:flood-results}). Across regions its losses are far more dispersed than chance would produce (spread 0.188; permutation $p<0.001$), against 0.053 ($p=0.25$) under GeoCRC. Pooling region-years instead of years into the single calibration exposes more regions: seven lie above 0.3, four of them significantly (Online Supplement~O6).

% source: figures/fig_wildfire-results.pdf <- experiments/EXP-004-fpa-fod/figure_redesign/fig_fire_results.py (CARD: EXP-004)
\begin{figure}[p]
\centering
\includegraphics[width=\linewidth]{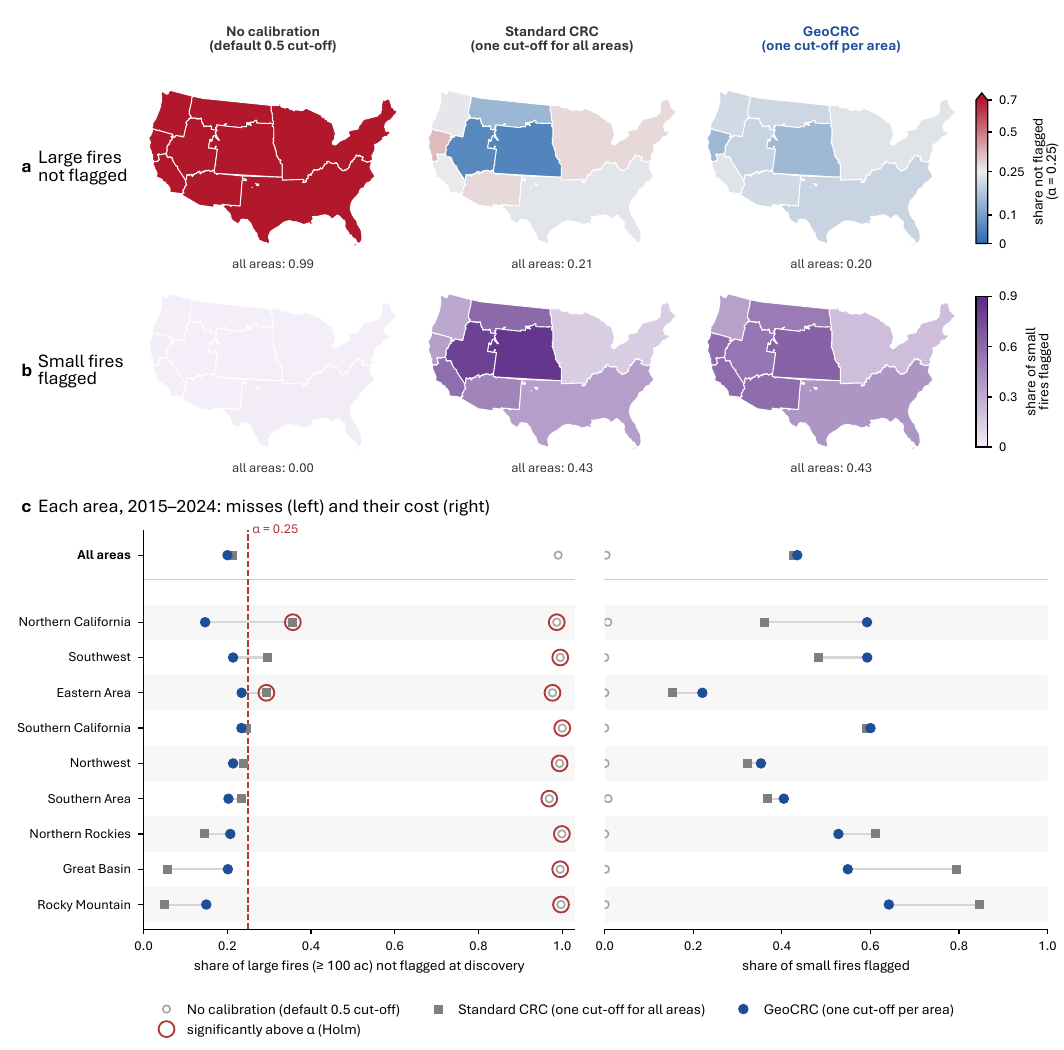}
\caption{Standard CRC misses large fires in California and the East; GeoCRC moves flags there from the interior West. \panel{a}Share of large fires not flagged at discovery in each GACC, 2015--2024, under the three rules at $\alpha=0.25$ (grey at $\alpha$, red above, blue below); no calibration is the default cut-off of 0.5. \panel{b}Share of small fires flagged (false alarms). \panel{c}Both quantities per GACC, ordered by the misses of standard CRC; top row, all areas; red rings as in Figure~\ref{fig:flood-results}.}
\label{fig:wildfire-results}
\end{figure}

\paragraph{Standard CRC leaves Northern California and the Eastern Area exposed} The classifier's default cut-off of 0.5 flags only 294 fires a year and leaves 99\% of large fires unflagged; it corresponds to no stated risk. Standard CRC leaves 21\% of large fires unflagged nationally, within the tolerance. It leaves 36\% unflagged in Northern California and 29\% in the Eastern Area, both significantly above 0.25 (Figure~\ref{fig:wildfire-results}). Across areas its losses are more dispersed than chance would produce (spread 0.107; $p<0.001$), against 0.032 under GeoCRC, where some unevenness remains ($p=0.012$). In the Rocky Mountain and Great Basin areas, by contrast, it misses only 5\% and 6\% of large fires. GeoCRC moves flags from these areas toward those where large fires were missed. The share of small fires flagged falls from 85\% to 64\% in the Rocky Mountains and rises from 36\% to 59\% in Northern California.

% source: figures/fig_earthquake-results.pdf <- experiments/EXP-001-earthquake-ipe/figure_redesign/fig_eq_results.py (CARD: EXP-001)
\begin{figure}[p]
\centering
\includegraphics[width=\linewidth]{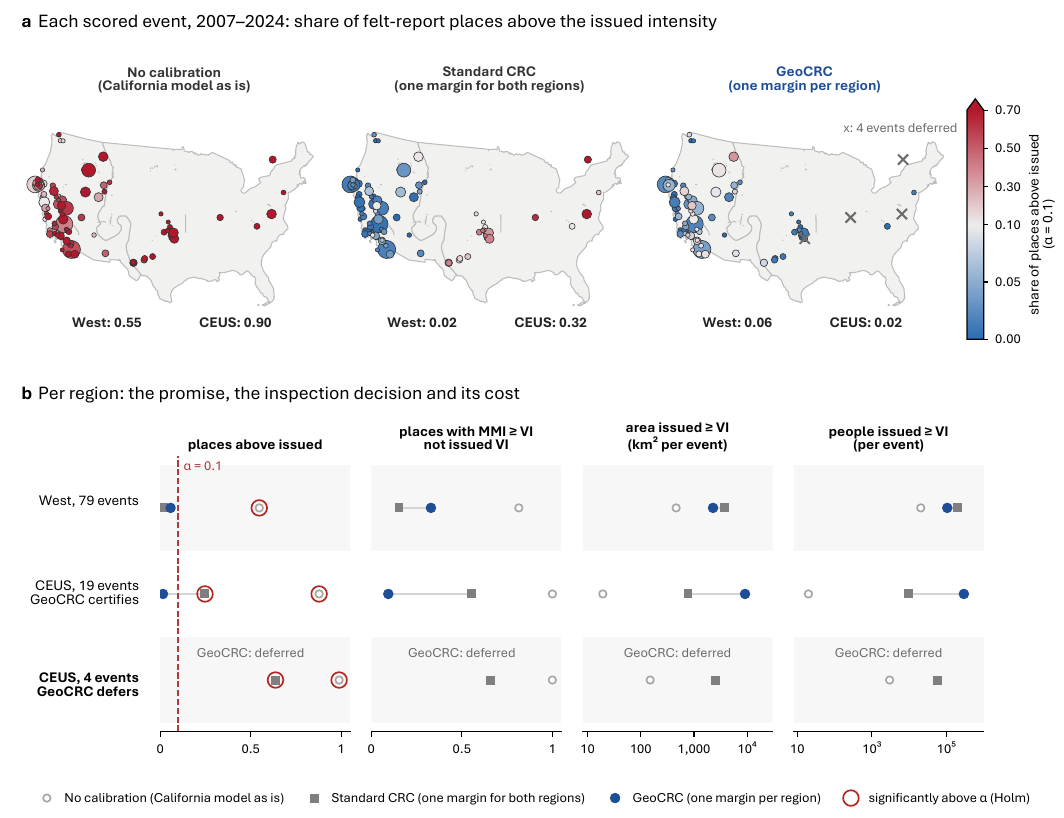}
\caption{A transferred model falls short where it was not fitted; GeoCRC restores the promise there and defers where history is short. \panel{a}Each scored event (2007--2024), coloured by its share of felt-report places above the issued intensity (grey at $\alpha=0.1$, red above, blue below; size, magnitude), under the three rules; crosses, events GeoCRC defers; below each map, the mean per region over the decided events. \panel{b}Per region, as means over events: the controlled risk, the share of places that felt MMI VI or more but were issued less, and the area and people issued MMI VI or more. The CEUS is split into the 19 events GeoCRC certifies and the four it defers; red rings, significantly above $\alpha$ over all scored events.}
\label{fig:earthquake-results}
\end{figure}

\paragraph{Standard CRC leaves the central and eastern United States exposed} The uncalibrated IPE underestimates 90\% of felt-report places in the CEUS and 55\% in the West. Standard CRC brings the West to 0.02 but leaves the CEUS at 0.32, significantly above 0.1 (Figure~\ref{fig:earthquake-results}). In the four CEUS events that GeoCRC defers, standard CRC leaves 64\% of places above the issued intensity. At Mineral, Virginia, in 2011 it issued intensity VI to none of the 26 places that reported VI. On the other CEUS events it issues intensity VI or more over only 770~km$^2$ per event, against 9,109~km$^2$ under GeoCRC. It leaves 55\% of the places that felt VI issued less, against 9\%. In the West the margin of standard CRC is the larger one, so it issues more area (3,748~km$^2$) and misses fewer VI places (15\% against 33\%).

\paragraph{The regional plug-in also removes the failures, without a guarantee} To separate the two parts of GeoCRC, we also ran it without the imagined unit. This regional plug-in holds each region's average past loss directly to the tolerance. It also leaves no region significantly above its tolerance (Online Supplement~O2). Its losses lie closer to the tolerance, and several flood and wildfire regions exceed it by point estimate. It offers no guarantee at the stated tolerance and no rule for when to defer.

\paragraph{The pattern holds for agency-style models and rules} Repeating the cases with agency-style models and rules gives the same pattern for flood and wildfire (Online Supplement~O5). Recalibrating the wildfire classifier in each area before one national cut-off does not close the gap. For earthquakes, a regionally refitted model closes the gap, but GeoCRC still defers the earliest CEUS events.

\subsection{The regional promise moves cost to where the model is weak}\label{sec:cost}

% source: figures/fig_cost.pdf <- experiments/EXP-005-risk-budget/fig_cost.py (CARD: EXP-005)
\begin{figure}[t]
\centering
\includegraphics[width=\linewidth]{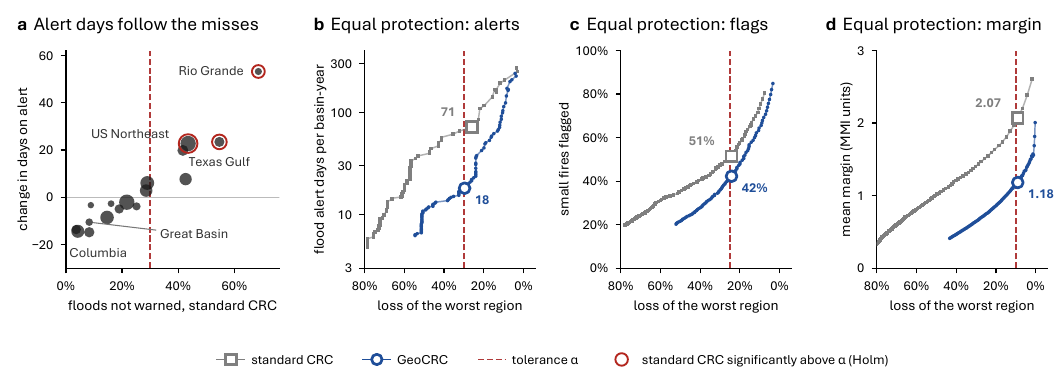}
\caption{GeoCRC spends more where standard CRC misses most, and less overall at equal protection of the worst region. \panel{a}Flood, $\alpha=0.3$: change in days on alert per basin-year from standard CRC to GeoCRC in each region, against the share of floods that standard CRC leaves unwarned (Pearson $r=0.95$; dot area, number of basins). \panel{b}Flood, \panel{c}wildfire and \panel{d}earthquake: mean loss of the worst region against cost, for tolerances swept in steps of 0.005. Large markers show the cheapest setting whose worst region stays within the tolerance of the case. Settings that defer half or more of the units (any, for wildfire) are left out; flood costs are on a log scale.}
\label{fig:cost}
\end{figure}

\paragraph{Cost follows the misses of standard CRC} Standard CRC alerts on 13.5 days per basin-year and GeoCRC on 16.8, but the change is not spread evenly. Across the 17 flood regions it follows the share of floods that standard CRC leaves unwarned ($r=0.95$; Figure~\ref{fig:cost}a). The five regions where this share exceeds 30\% gain 8 to 53 days, the Rio Grande region from 4.5 to 58. Regions where the forecast is strong lose days, the Columbia from 26 to 12 and the Great Basin from 18 to 8. Under both rules most alerts are not followed by a flood (81\% under standard CRC, 84\% under GeoCRC). Wildfire flags move in the same way at an almost unchanged national total. GeoCRC flags about 36,000 instead of 35,300 fires a year and catches 1,708 instead of 1,692 large ones.

\paragraph{At equal protection of the worst region, GeoCRC is cheaper than standard CRC} At the same tolerance, standard CRC can cost less only because it lets some regions exceed it. A fairer comparison asks what each rule costs when its worst region just meets the case's tolerance (Figure~\ref{fig:cost}b--d). To keep every flood region at or below 0.3, standard CRC must alert on 71 days per basin-year, against 18 under GeoCRC. Small fires flagged show the same order (51\% against 42\%), as do earthquake margins (2.07 against 1.18 MMI units). At this setting GeoCRC defers two of the 102 earthquakes, and standard CRC none. A single setting reaches the weakest region only by being more cautious elsewhere than those regions need. The saving comes from calibrating within regions, and the regional plug-in costs about the same as GeoCRC. Correcting the regional bias of the intensity model first is cheaper still for earthquakes (0.87). The comparison uses realised losses and is therefore made in hindsight (Online Supplement~O4).

\paragraph{The tolerance sets the budget} A stricter promise costs more under any rule, and the skill of the forecast decides how much. At $\alpha=0.2$ GeoCRC needs 42 days on alert per basin-year, and at $\alpha=0.1$ it needs 163. At $\alpha=0.1$, 31\% of region-years are certified only by alerting every day, and 2\% are deferred. Without near-constant alerts this forecast cannot warn nine floods in ten in flash-flood regions, because rain that has not yet fallen is hard to anticipate. In the wildfire case, $\alpha=0.1$ requires flagging 74\% of small fires, since an AUC of 0.77 separates large from small fires only in part. A short history has a similar price. Calibrated on only its last three years with floods, each flood region still keeps its promise, but alerts on 87 days per basin-year (Online Supplement~O8). These numbers show what a stricter tolerance would cost with the current model, and where a better model would pay off most.

\FloatBarrier
\section{Discussion}\label{sec:discussion}

\subsection{Trustworthy decisions from imperfect GeoAI models}

Much of the effort in GeoAI goes into better models, and better models matter. We argue, however, that trustworthy decision-making is as pivotal a frontier for GeoAI as further accuracy gains, at least wherever safety is at stake. This is the core of decision-centred GeoAI. A decision in disaster management has to be taken today, with the model at hand. The case studies show that an imperfect model can serve such decisions once its risk is controlled where it is used. Used as they are, none of the three models states how often its decisions fail, yet with GeoCRC each supports decisions with a stated risk in each region. Where a model cannot, the method says so. Better models will reduce this uncertainty but not remove it.

Turning a prediction into a decision that can be trusted takes three steps, and the case studies show what each contributes. The first is to name the risk that matters, such as a flood without warning, a growing fire without escalated attack or a place whose shaking is underestimated. This choice, together with the tolerance, belongs to the decision maker. It turns an abstract measure of model quality into a quantity that an agency can be held to. The second is to control that risk where decisions are taken. One calibration for a whole territory kept its overall promise in every case, but whole regions failed. Such a calibration assumes that the model errs alike everywhere; GeoCRC writes spatial heterogeneity into the guarantee itself. Calibrating within regions removed those failures, even without the conformal correction. The correction adds a guarantee at the stated tolerance and a rule for when to defer. The third is to know where not to decide. GeoCRC deferred the four earliest CEUS events, where the other rules failed worst, and so avoided a false assurance.

These steps produce a qualified answer rather than a map alone. The answer contains a decision, the risk it controls, what that costs in each region, and where the decision is left to experts. Because costs are reported in the units of the decision, the answer is also a map of where a model is fit for use. Spatial data quality has long applied this criterion to data \citep{devillers2010thirty}. Across the 17 regions, $\lambda$ follows the share of floods that the model warns without calibration (Spearman $\rho=0.82$). A weak model therefore yields an expensive or a deferred decision rather than a false assurance, and a strong model yields a cheap one. Persistence, which alerts when today's flow is already high, keeps the same regional promise only with about 64 alert days per basin-year, against 17 for the LSTM. A better model buys the same promise more cheaply.

Adopting this approach requires no new model. An agency needs the model's past predictions and the observed outcomes in each region, a loss and a tolerance agreed with those at risk, and regions it already uses. The calibration is then a simple computation, repeated before each season or event.

\subsection{Towards decision-centred GeoAI}

The case studies point beyond themselves. In decision-centred GeoAI, a system is judged less by the accuracy of its maps than by the decisions it can support. A model then becomes one component of a decision infrastructure with an explicit and auditable risk contract. The contract states which failure is limited, at which tolerance, on which units, and who bears the risk that remains. Geospatial foundation models make this more pressing, because one model may serve many decisions, each with its own loss, tolerance and regions \citep{mai2024opportunities}. A light risk-control layer for each decision would separate building the model from answering for the decision. We see three shifts that would make such systems possible.

\paragraph{Risk will be designed with its users, around impacts rather than hazards} We controlled hazard outcomes, whereas agencies ultimately care about impacts, the people and assets that a warning protects \citep{wmo2015impact}. A loss that does not match the decision can protect the wrong places. Our earthquake loss counts all felt places, and in the West it leaves 33\% of the places that felt intensity VI issued less, against 15\% under standard CRC. A loss could instead weight a missed flood or an underestimated place by the people exposed. Real responses also escalate in stages, from watch to warning to evacuation. Risk control for such sequences, and for several risks at once \citep{angelopoulos2025learn}, is largely open.

\paragraph{Guarantees will need to hold across scales and under change} The same data divided differently give different promises, a version of the modifiable areal unit problem \citep{openshaw1984modifiable} for guarantees rather than for statistics. In the flood case, standard CRC fails significantly in 2 of 8 large regions but in 5 of 48 small ones. Calibrated on the 8 large regions, GeoCRC leaves 12 of the 48 small ones above the tolerance by point estimate. Calibrated on the small ones, it leaves 7 (Online Supplement~O7). Promises for nations, regions and communities should therefore nest, and places with short records need guarantees that borrow history from similar places \citep{gibbs2025conformal}. Guarantees must also hold as climate, land use and the recording of hazards change, where online and weighted risk control offer weaker statements \citep{feldman2023achieving,farinhas2024nonexchangeable}. Auditing such promises requires records of what was decided, when, and with what consequence.

\paragraph{The tolerance is a societal choice, and its consequences must be shared fairly} A tolerance decides how much residual risk a region carries and, across regions, who carries it. It should be set openly with those who bear the risk. Like equal coverage across groups \citep{romano2020malice}, equal risk across regions comes at unequal cost, a value judgement that maps can make visible. Deferral raises its own question. The regions that a model cannot serve may also be those with the fewest experts, so deferral should come with expert support and data collection \citep{anderson2026responsible}. Selective risk control, which learns where to decide automatically while keeping a guarantee, could help to place that support \citep{xu2025selective,bai2026conformal,moon2026error}. A statistical guarantee must also be communicated without creating a false sense of safety.

\subsection{Limitations}

Our results come with limitations. The guarantee is an average over the future units of a region, and it covers the chosen loss only. Parts of a region can fare worse than the whole. Of the flood basins, 29\% missed more than 30\% of their floods. With a median of eight floods per basin, about 23\% would do so by chance alone. Among basins with at least ten floods, 26\% did, against 17\% expected by chance (Online Supplement~O7). It assumes that the units of a region are exchangeable over time, although neighbouring years can be linked, for example by El Ni\~no or multi-year droughts. The losses of GeoCRC show no trend over the scored years in any case (Online Supplement~O9). A persistent offset in the Eastern Area of the wildfire case shows how gradual change can weaken this assumption. The cost is reported, not controlled. For floods, the promise covers years with floods, and years without floods count only in the cost. The labels are imperfect: felt reports exist only where people report, and gauges observe river floods but not pluvial or coastal flooding. Finally, the case studies are retrospective. We chose the losses and tolerances to illustrate the method, and no agency acted on the settings they produced. In practice, both should be set with the agencies and the people at risk.

\section{Conclusion}\label{sec:conclusion}

No GeoAI model is a silver bullet for disaster management, because better models reduce uncertainty but do not remove it. Risk control does not make a model perfect, but it can make the decisions taken with it trustworthy. GeoCRC keeps a risk that the decision maker defines within a tolerance, in each expert-defined region, at a cost that it makes visible, and it leaves to experts the regions where history is too short.

The case studies on floods, wildfires and earthquakes showed the same pattern. One calibration for the whole territory kept its overall promise while whole regions failed. Calibrating within regions removed those failures and moved cost to where the model was weak; at equal protection of the worst region it cost less than one calibration for the whole territory. Where history was too short, GeoCRC deferred rather than offering a false assurance.

The approach applies to any hazard decision that can be written as a rule with an adjustable setting and a loss that the decision maker defines. The Python package \texttt{geocrc} makes it available for such decisions. More broadly, we see decision-centred GeoAI as a direction for the next generation of the field. In it, risks are designed with their users, guarantees hold at the scales where decisions are made, and the consequences are shared fairly. Better models will keep coming. What makes them most useful in a disaster is a decision that states its risk, keeps it within a tolerance and says where it should not be taken.

\section*{Competing interests}
The authors declare no competing interests.

\section*{Declaration of generative AI use}
During the preparation of this work, the authors used Claude Opus 5.5 (Anthropic) to polish the language of the manuscript and to help build the interactive visualisations of the online supplement. Generative AI was not used to develop the research idea. The authors reviewed and edited all output and take full responsibility for the content of the publication.

\section*{Data and code availability}
All data are public. We used Caravan v1.6 \citep{kratzert2023caravan}, HydroBASINS v1c \citep{lehner2013global}, the seventh edition of FPA FOD \citep{short2026fpafod} and gridMET \citep{abatzoglou2013development}. We also used the NIFC GACC boundaries \citep{nifc2024gacc} and USGS ComCat and ``Did You Feel It?'' data for events of magnitude 4.5 or more in 2000--2024 \citep{wald1999utilization}. The NSHM domain boundary \citep{petersen2020update} and the GHS-POP 2020 population grid \citep[release R2023A;][]{schiavina2023ghspop} complete the data. GeoCRC is available as the open-source Python package \texttt{geocrc} (\texttt{pip install geocrc}). The package, the code that reproduces every figure and table, with download links for these data, and the Online Supplement are available at \url{https://peng-luo.com/geocrc/}.

\section*{Project page and online supplement}
The project page at the same address introduces this article. It animates the research problem and the step from standard CRC to GeoCRC on the flood case, and maps the regional results of the three cases. It also holds the Online Supplement (Sections O1--O9), with interactive figures and downloadable tables. The Supplementary Material (Sections S1--S3) follows the references.

\bibliographystyle{elsarticle-harv}
\bibliography{02_references}

\clearpage
\begin{center}{\Large\bfseries Supplementary Material}\end{center}
\setcounter{section}{0}\setcounter{figure}{0}\setcounter{table}{0}\setcounter{equation}{0}\setcounter{proposition}{0}
\renewcommand{\thesection}{S\arabic{section}}
\renewcommand{\thefigure}{S\arabic{figure}}
\renewcommand{\thetable}{S\arabic{table}}
\renewcommand{\theequation}{S\arabic{equation}}
\renewcommand{\theproposition}{S\arabic{proposition}}
\renewcommand{\theHsection}{S\arabic{section}}
\renewcommand{\theHfigure}{S\arabic{figure}}
\renewcommand{\theHtable}{S\arabic{table}}
\renewcommand{\theHequation}{S\arabic{equation}}
\renewcommand{\theHproposition}{S\arabic{proposition}}

This Supplementary Material gives the regional guarantee of GeoCRC (Section~\ref{sec:S1}) and the settings and regions of the three cases (Section~\ref{sec:S2}). All further results are in the Online Supplement, an interactive web page at \url{https://peng-luo.com/geocrc/}. Section~\ref{sec:S3} lists its contents. The code that produces every table and figure is in the repository given in the data and code availability statement of the main text.

\section{Regional guarantee, minimum history and plug-in rule}\label{sec:S1}

Throughout, a unit $u$ has a loss function $L_u:\Lambda\to[0,B]$ that is non-decreasing in the threshold $\lambda$, with $L_u(\lambda_{\min})\le\alpha$, and $\lambda$ is chosen on a finite grid $\lambda_{\min}=\lambda_1<\dots<\lambda_M$. For the earthquake margin, where a larger $\lambda$ is more cautious, the same arguments hold with the order of the grid reversed.

\paragraph{Regional guarantee (Proposition 1 of the main text)} Fix region $g$ and time $t$. The calibration set $\mathcal{C}_g(t)$ and the new unit $u^\ast$ are determined by location and time only, so conditioning on them does not use any loss. Write $n=n_g(t)$ and assume $n\ge\lceil B/\alpha-1\rceil$. Let $\hat\lambda_g$ be the largest grid value with $(\sum_{u\in\mathcal{C}_g(t)}L_u(\lambda)+B)/(n+1)\le\alpha$, or $\lambda_{\min}$ if none exists. Define the oracle $\lambda'=\max\{\lambda:\ \frac{1}{n+1}\sum_{u\in\mathcal{C}_g(t)\cup\{u^\ast\}}L_u(\lambda)\le\alpha\}$, which is a symmetric function of the $n+1$ loss functions. Because $L_{u^\ast}\le B$, the oracle condition holds at $\hat\lambda_g$, so $\lambda'\ge\hat\lambda_g$ and $L_{u^\ast}(\hat\lambda_g)\le L_{u^\ast}(\lambda')$. By exchangeability within the region, $\mathbb{E}[L_{u^\ast}(\lambda')]=\mathbb{E}\big[\frac{1}{n+1}\sum L_u(\lambda')\big]\le\alpha$. Hence $\mathbb{E}[L_{u^\ast}(\hat\lambda_g)\mid g]\le\alpha$. This is the argument of \citet{angelopoulos2024conformal} applied within one region; the regional statement is the risk-control analogue of Mondrian conformal prediction \citep{vovk2005algorithmic}.

\paragraph{Minimum history} At the most cautious value $\lambda_{\min}$ the condition reads $(\sum L_u(\lambda_{\min})+B)/(n+1)\le\alpha$, which with $L_u\ge0$ requires $B/(n+1)\le\alpha$, that is $n\ge B/\alpha-1$. With fewer past units no setting can be certified and the region is deferred. For $B=1$ the floor is 9 units at $\alpha=0.1$, 3 at $\alpha=0.25$ and at $\alpha=0.3$, and 19 at $\alpha=0.05$.

\paragraph{Units without an event} A unit enters calibration only if it contains at least one event of the kind its loss counts: a region-year with floods, a GACC-year with large fires, or an earthquake with at least 30 felt-report boxes. A unit without such an event has no loss, and $n$ and the floor count only units with one. The selection depends only on whether a unit contains an event and is applied in the same way to past and new units. The selected units therefore remain exchangeable, and the argument above gives $\mathbb{E}[L_{u^\ast}(\hat\lambda_g)\mid g,\ u^\ast\text{ has an event}]\le\alpha$. This is the label-conditional form of Mondrian conformal prediction \citep{vovk2005algorithmic}. A region-year without floods still receives a setting, and its alert days count in the cost.

\begin{proposition}[Plug-in as CRC at a larger tolerance]\label{prop:plugin}
The plug-in rule $\tilde\lambda=\max\{\lambda:\ \frac1n\sum_{u}L_u(\lambda)\le\alpha\}$ equals the CRC threshold at tolerance $\alpha'=\alpha+(B-\alpha)/(n+1)$. Under the conditions above it therefore satisfies $\mathbb{E}[L_{u^\ast}(\tilde\lambda)]\le\alpha+(B-\alpha)/(n+1)$, and never sets a more cautious setting than CRC at $\alpha$.
\end{proposition}

\begin{proof}
The CRC condition at $\alpha'$ is $\sum L_u(\lambda)+B\le(n+1)\alpha'=n\alpha+B$, that is $\frac1n\sum L_u(\lambda)\le\alpha$, the plug-in condition. The bound follows from Proposition 1 at $\alpha'$. Since the CRC condition at $\alpha$, $\frac1n\sum L_u\le\alpha-(B-\alpha)/n$, implies the plug-in condition, $\tilde\lambda\ge\hat\lambda$.
\end{proof}

With $B=1$ the plug-in's guaranteed level is $\alpha+(1-\alpha)/(n+1)$. In our cases it is 0.33 to 0.39 for flood (7 to 20 earlier region-years with floods), 0.28 to 0.30 for wildfire (13 to 22 earlier years), 0.13 to 0.25 in the CEUS (5 to 27 earlier events) and 0.11 to 0.13 in the West. Because $\tilde\lambda\ge\hat\lambda$ on the same past data, the plug-in's realised loss is at least that of GeoCRC in every unit. Paired tests of the two rules are therefore uninformative.

\section{Settings and regions of the three cases}\label{sec:S2}

\begin{figure}[!htb]
\centering
\includegraphics[width=\linewidth]{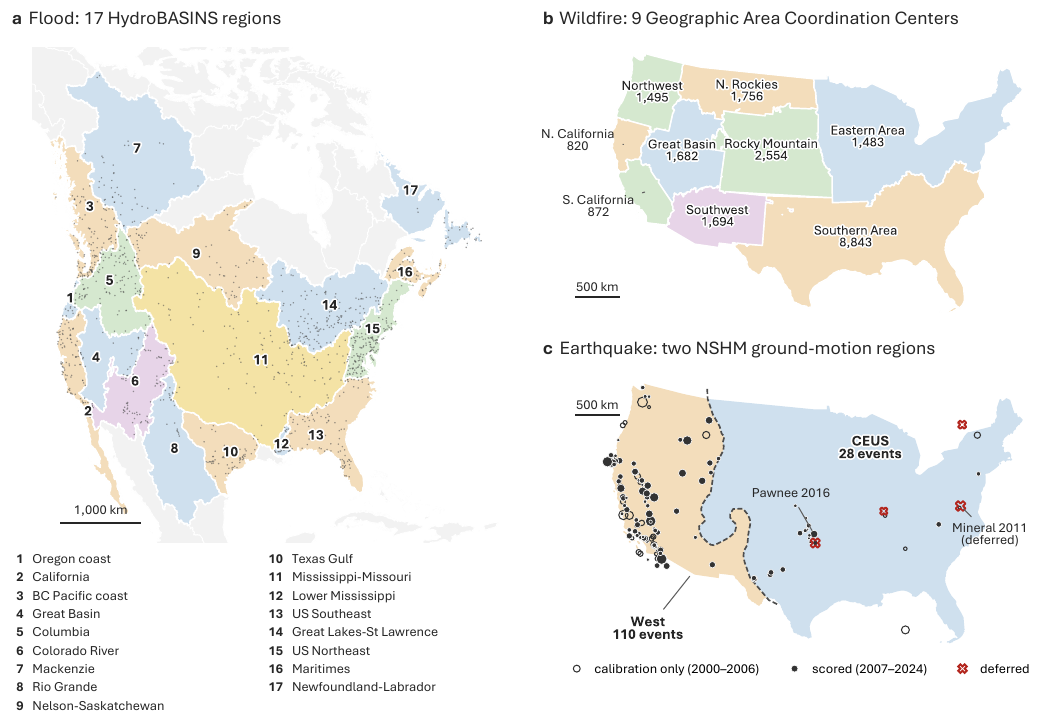}
\caption{The regions of the three case studies. \panel{a}Flood: the 17 HydroBASINS level-3 regions with at least ten study basins, numbered from west to east and named in the key (Online Supplement~O1 gives their identifiers, areas and gauges); dots, the 1,207 study gauges; grey, land outside the study regions. \panel{b}Wildfire: the nine Geographic Area Coordination Centers of the conterminous United States, with the number of large fires ($\geq$100 acres) discovered in 2015--2024. \panel{c}Earthquake: the western (West) and central-eastern (CEUS) ground-motion regions of the US National Seismic Hazard Model, separated by its 1996--2018 boundary (dashed). Circles, the 138 mainshocks of magnitude 4.5 or more in 2000--2024, sized by magnitude; open, calibration only (2000--2006); filled, scored (2007--2024); red crosses, the four CEUS events that GeoCRC defers because they have fewer than nine earlier CEUS events. Projections: North America Albers equal-area (a), CONUS Albers equal-area, EPSG:5070 (b, c).}
\label{fig:regions}
\end{figure}

Table~\ref{tab:case-settings} lists the settings of the three cases, and Figure~\ref{fig:regions} maps their regions. Online Supplement~O1 gives the data, models, decision grids and periods in full.

\begin{table}[!htb]
\centering
\caption{Settings of the three case studies (summarised in Figure~3 of the main text). All predictors use only information available at decision time and were fitted before the calibration period.}
\label{tab:case-settings}
\footnotesize
\begin{tabularx}{\linewidth}{>{\raggedright\arraybackslash}p{2.3cm}>{\raggedright\arraybackslash}X>{\raggedright\arraybackslash}X>{\raggedright\arraybackslash}X}
\toprule
 & Flood alerts & Wildfire flags & Earthquake intensity \\
\midrule
Decision & Alert a basin on evening $t$ for days $t+1$ to $t+3$ & Flag a new fire for escalated initial attack at discovery & Issue a conservative intensity at every place; inspect first where it reaches MMI VI \\
GeoAI model & LSTM forecast of the highest flow in the next 3 days, trained 1982--1997 & XGBoost probability that a fire reaches 100 acres, trained 1992--2001 (AUC 0.77) & California intensity prediction equation used nationwide \\
Setting $\lambda$ & Alert multiplier on the model's own 2-year flow & Probability cut-off & Margin added to the predicted intensity (MMI units) \\
Unit & Region $\times$ water year & Region $\times$ fire year & Earthquake \\
Loss & Share of floods not warned 1--3 days ahead & Share of large fires not flagged & Share of felt-report places above the issued intensity \\
Cost & Days on alert per basin-year & Share of small fires flagged & Area issued MMI $\ge$ VI per event \\
Regions & 17 HydroBASINS level-3 regions & 9 Geographic Area Coordination Centers & 2 NSHM ground-motion regions (West, CEUS) \\
Data & 1,207 Caravan basins, US and Canada & 2.64 million fires, FPA FOD 1992--2024 & 138 mainshocks $M\ge4.5$ with felt reports, 2000--2024 \\
Calibration / scoring & from 1998 / 2007--2018 & from 2002 / 2015--2024 & from 2000 / 2007--2024 \\
Scored units & 204 region-years (199 with floods) & 90 GACC-years & 102 events \\
$\alpha$; $n_{\min}$ & 0.3; 3 & 0.25; 3 & 0.1; 9 \\
\bottomrule
\end{tabularx}
\end{table}

% source: figures/figS_regions.pdf <- experiments/EXP-005-risk-budget/fig_regions.py (CARD: EXP-005)

\section{Contents of the Online Supplement}\label{sec:S3}

The Online Supplement (\url{https://peng-luo.com/geocrc/}) holds the regional results, the checks and their data. Its figures are interactive, and every table can be downloaded. Table~\ref{tab:online} lists its sections.

\begin{table}[ht]
\centering
\caption{Sections of the Online Supplement and their main results.}\label{tab:online}
\small
\begin{tabularx}{\linewidth}{>{\raggedright\arraybackslash}p{4.2cm}>{\raggedright\arraybackslash}X}
\toprule
Section & Main result\\
\midrule
O1 Data, models and decisions & Data sources, model specifications, decision grids, losses, costs and periods of each case; the 17 flood regions.\\
O2 Regional failures at the main-text tolerances & Standard CRC fails significantly in three flood regions, two wildfire areas and the CEUS. GeoCRC and the regional plug-in fail in none.\\
O3 Power of the regional test and chance exceedances & The test detects only clear excesses. GeoCRC's few regions above $\alpha$ by point estimate are well within chance.\\
O4 Tolerance sweep and cost at equal protection & Standard CRC fails significantly from $\alpha=0.15$ in the flood case, from 0.2 in the wildfire case and at every tolerance in the earthquake case; GeoCRC fails at none. At equal protection of the worst region, GeoCRC costs less.\\
O5 Agency-style rules and model recalibration & A fire-danger rule, a recalibrated classifier and other flood alert scales leave regions failing under standard CRC, but none under GeoCRC. A regionally refitted intensity equation closes the earthquake gap.\\
O6 Robustness to data and modelling choices & Standard CRC still fails, and GeoCRC still does not, under other basin attributes, flood definitions, wildfire features and earthquake calibration periods.\\
O7 Learned regions, scale and variation within regions & Regions learned from data do not improve on the expert partitions. Coarse audits hide the failures of standard CRC. Misses vary between the basins of a region.\\
O8 Short history: higher cost, same risk & A short history raises the cost, not the risk. Calibrated on its last three years with floods, every flood region stays within the tolerance, at 87 alert days per basin-year.\\
O9 No trend in losses over time & GeoCRC's losses show no trend over the scored years in any case.\\
\bottomrule
\end{tabularx}
\end{table}

\FloatBarrier

\end{document}